%% file: iclr2027_conference.tex
\documentclass{article}
\usepackage[T1]{fontenc} 
\usepackage{iclr2027_conference,times}

\input{math_commands.tex}

\usepackage{url}

\usepackage{xcolor}
\usepackage{colortbl}
\usepackage{booktabs}
\usepackage{multirow}
\usepackage{graphicx}
\usepackage{adjustbox}
\usepackage{float}
\usepackage{longtable}
\usepackage{tabularx}
\usepackage{placeins}
\usepackage[hidelinks]{hyperref}
\definecolor{newrow}{HTML}{EAF2FB}
\definecolor{emphblue}{HTML}{EAF2FB}

\title{\raggedright NetAgent: Agentic Wireless Base-Station Planning with Differentiable \mbox{Propagation Optimization}}

\author{%
  \textbf{%
    \href{mailto:24012100069@stu.xidian.edu.cn}{Kailong Wang}\quad
    \href{mailto:xcwang_1@stu.xidian.edu.cn}{Xiucheng Wang}\quad
    \href{mailto:24012100067@stu.xidian.edu.cn}{Junxi Huang}\quad
    \href{mailto:24012100068@stu.xidian.edu.cn}{Meitong Shen}}\\
  \textbf{%
    \href{mailto:25012100010@stu.xidian.edu.cn}{Yuehan Kou}\quad
    \href{mailto:25012100050@stu.xidian.edu.cn}{Leihao Zhao}\quad
    \href{mailto:25022100039@stu.xidian.edu.cn}{Yiru Yao}\quad
    \href{mailto:nancheng@xidian.edu.cn}{Nan Cheng}}\\[3pt]
  Xidian University, Xi'an, China\\[2pt]
  {\small\texttt{\{24012100069,xcwang\_1,24012100067,24012100068\}@stu.xidian.edu.cn}}\\
  {\small\texttt{\{25012100010,25012100050,25022100039\}@stu.xidian.edu.cn}}\\
  {\small\texttt{nancheng@xidian.edu.cn}}%
}

\newcommand{\rev}[1]{#1}
\newcommand{\expcap}[1]{#1}
\newcommand{\measCap}[1]{#1}
\newcommand{\expcaption}[1]{\caption{#1}}
\newcommand{\meascaption}[1]{\caption{#1}}
\definecolor{mainred}{HTML}{9B1C1C}
\newcommand{\mainmethod}[1]{\textcolor{mainred}{#1}}
\newcommand{\best}[1]{{\bfseries\boldmath #1}}
\newcommand{\result}[1]{#1}

\iclrfinalcopy
\begin{document}

\maketitle
\lhead{Accepted at ICLR 2027}

\begin{abstract}
Base-station planning must provide coverage in service regions while limiting received power in protected regions. Transmitter locations, power allocation, and station count jointly determine these regional outcomes. Therefore, an agentic electromagnetic solver: NetAgent, was proposed to address this constrained inverse-design problem by optimizing latent inputs to a frozen RadioDiff-based radio-map generator trained without prescribed transmitter locations. Regional losses are differentiated through a short deterministic denoising process, through which the radio map for each transmitter and its power weight are updated together. Once optimization is complete, the dominant peak of each map is used to determine a deployment coordinate within the permitted region; because the transmitters are optimized jointly, nested deployments ordered by power weight are produced, after which a constraint-first rule is applied to select the number of stations. Meanwhile, drawing and natural-language inputs are translated into the same regional masks and numerical requirements, so either input mode can be handled by the same planning procedure. The resulting deployments are evaluated using both independent electromagnetic simulations on frozen urban scenarios and received-signal measurements in physical obstacle layouts. To distinguish the effects of placement from those of power allocation, fixed-count comparisons are conducted, while source-selection variants are used to assess the performance and computational cost of shared count selection. \result{With shared count selection, the mean decision time is reduced by $72.8\%$, while a mean measured Score of $3.999$ is achieved by NetAgent across the physical settings.}
\end{abstract}

\section{Introduction}
\label{sec:introduction}
\begin{figure}[t]
\centering
\includegraphics[width=0.95\linewidth]{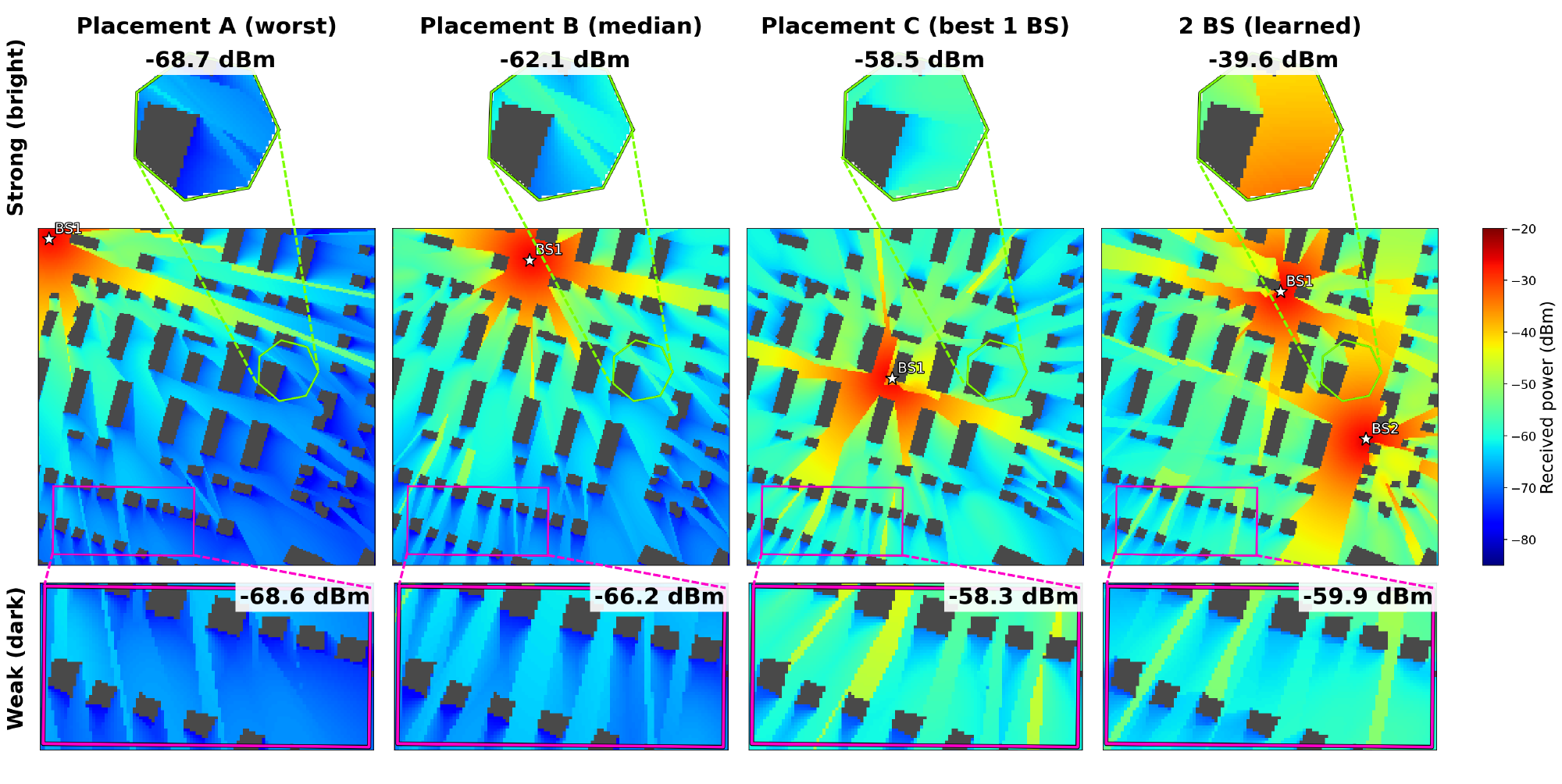}
\expcaption{\expcap{Service coverage and quiet-zone protection jointly constrain station locations and transmit powers.}}
\label{fig:motivation}
\end{figure}

Base-station placement must provide coverage in service regions and suppress received power in protected regions. Transmitter locations, transmit powers, and station count jointly determine the received-power distribution through geometry-dependent propagation. Figure~\ref{fig:motivation} illustrates the resulting coverage--suppression conflict.

Site-specific electromagnetic simulation resolves reflections, diffraction, and occlusion, but multi-station search becomes combinatorial \citep{sato2024bayesian}. The 3GPP channel model in TR~38.901 provides a standardized modeling reference for system evaluation \citep{3gpp38901}. Statistical channel models and learned radio-map predictors provide alternative propagation estimates for evaluating candidate locations \citep{9354041,10764739}. NetAgent optimizes the latent inputs of a radio-map generator and extracts the transmitter location from the optimized map.

\rev{NetAgent jointly optimizes per-transmitter radio maps and transmit-power weights, then reuses these maps for station-count selection.} We retrain a RadioDiff-based architecture without its original condition encoder, freeze the resulting prior, and optimize its spatial inputs through a short deterministic denoising trajectory. One maximum-count optimization produces weight-ranked deployment prefixes. A constraint-first rule selects the smallest feasible prefix or, if none is feasible, the prefix with minimum violation.

Changes in service thresholds, protected regions, or permitted sites require repeated placement decisions. A frozen radio-map prior and shared count optimization reduce this computation. We evaluate the resulting deployments using independent electromagnetic simulation and physical received signal strength (RSS) measurements. The main contributions are as follows.
\begin{itemize}\setlength{\itemsep}{1pt}
\item A radio-map optimization method jointly updates per-transmitter radio maps and transmit-power weights, then extracts deployment coordinates from the dominant peaks within the permitted regions.
\item A shared station-count method reuses one multi-source optimization to construct weight-ranked deployments and applies constraint-first count selection.
\item Evaluation of fixed-count quality, uniform-power placement, source selection, runtime, and measured RSS. Single-transmitter measurements compare placement at common nominal power, while multi-source measurements resolve the coverage--suppression trade-off.
\end{itemize}

\section{Related Work}
\label{sec:related_work}
\paragraph{Base-station planning.}
Existing planners include joint Bayesian optimization of location and transmit power \citep{sato2024bayesian}, learned placement surrogates \citep{yapar2026learningcoveragepoweroptimaltransmitter}, integrated access and backhaul planning \citep{zhang2025iab}, digital-twin reinforcement learning \citep{lee2025autobsautonomousbasestation}, and language-guided siting \citep{deng2025teleplannetaidrivenframeworkefficient,quan2025largelanguagemodelagents}. NetAgent optimizes per-transmitter radio maps and derives deployments for several station counts from one optimization.

\paragraph{Learned and differentiable propagation.}
RadioUNet and PMNet predict radio maps from environmental and transmitter inputs \citep{9354041,lee2024pmnet}. RadioDiff uses conditional diffusion for radio-map prediction \citep{10764739}, with extensions covering spatial granularity and dynamic environments \citep{fang2025radioformermultiplegranularityradiomap,quang20263ddynamicradiomap,wang2026tutoriallearningbasedradiomap}. Differentiable ray tracing connects propagation to continuous optimization \citep{10465179,aoudia2026sionnarttechnicalreport,11152946}. NetAgent optimizes latent inputs to a frozen radio-map prior and extracts transmitter coordinates from the resulting maps.

\paragraph{Generative inverse design and agents.}
Diffusion priors support inverse problems through pretrained denoising structure \citep{chihaoui2025diffusion}, and guided diffusion supports simulator-based inverse design \citep{vlastelica2023diffusion}. NetAgent combines a frozen diffusion prior with regional coverage constraints, transmitter localization, and prefix-based station-count selection. Language-based siting agents provide a natural task interface \citep{wang2024largelanguagemodelcatalyst}. The drawing and language interfaces specify regional constraints for the same differentiable planner.

\section{Problem Formulation}
\label{sec:problem}
Let $B\in[0,1]^{H\times W}$ denote an OpenStreetMap (OSM)-derived building mask and $\Omega=\{u:B(u)<0.5\}$ its free-space pixels.\footnote{Map data from OpenStreetMap contributors under ODbL at \url{https://www.openstreetmap.org/copyright}.}
A task specifies permitted transmitter deployment regions $\mathcal D_k$, Strong regions $\mathcal S_i$, and Weak regions $\mathcal W_j$. Their geometry is represented by circle, ellipse, rotated-rectangle, or polygon masks. We seek $x_k\in\mathcal D_k\cap\Omega$ and normalized transmit-power weights $w_k\geq0$ with $\sum_k w_k=1$.

Given the per-transmitter received-power map $P_k(u;x_k)$ at nominal transmit power, the aggregate received-power map is
\begin{equation}
P(u)=10\log_{10}\!\left(\sum_{k=1}^{K}K w_k10^{P_k(u;x_k)/10}\right).
\label{eq:power_fusion}
\end{equation}
The total transmit power is $K$ times the nominal per-station power. Uniform weights allocate nominal power to every transmitter. Learned weights redistribute this fixed-count budget, which scales with $K$ across counts.

Regional thresholds $\tau_i^s,\tau_j^w$ and required fractions $\rho_i^s,\rho_j^w$ define
\begin{align}
C_i^s&=\frac{1}{|\mathcal S_i|}\sum_{u\in\mathcal S_i}\mathbf1[P(u)\geq\tau_i^s], &
S_j^w&=\frac{1}{|\mathcal W_j|}\sum_{u\in\mathcal W_j}\mathbf1[P(u)\leq\tau_j^w],\nonumber\\
C_g&=\frac{1}{|\Omega|}\sum_{u\in\Omega}\mathbf1[P(u)\geq\tau^g], &
M&=\min_i\overline P_i^s-\max_j\overline P_j^w.
\label{eq:regional_metrics}
\end{align}
Here $\overline P$ is the arithmetic mean of received-power values in dBm over a region's free-space pixels. Aggregate Strong coverage $S$ and Weak suppression $W$ average the respective regional fractions. Joint feasibility requires every $C_i^s\geq\rho_i^s$, every $S_j^w\geq\rho_j^w$, and $M\geq M_{\min}$. Whole-map coverage is an additional utility objective. WinProp evaluates the final urban deployments \citep{altair2024winprop}.

\section{NetAgent}
\label{sec:method}
\begin{figure}[t]
\centering
\includegraphics[width=0.95\linewidth]{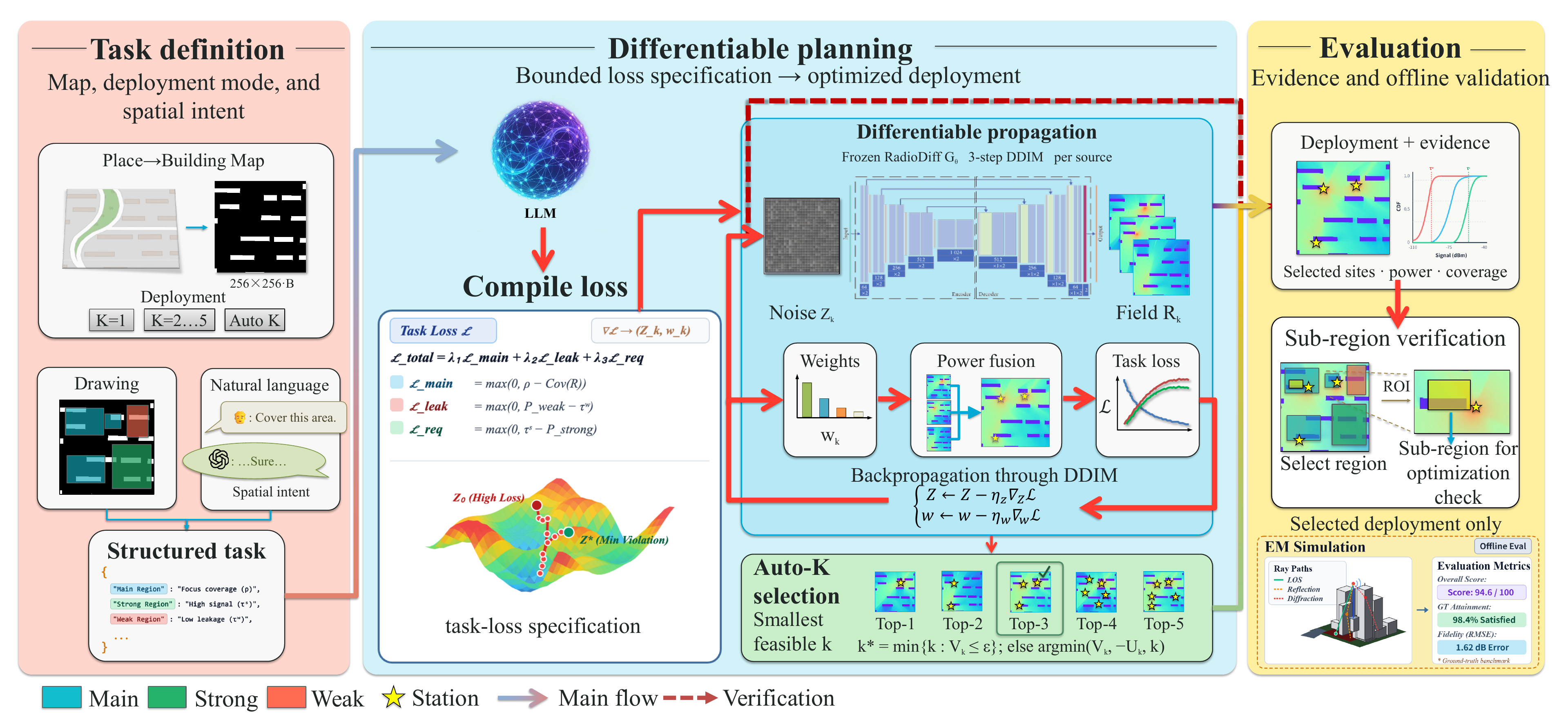}
\expcaption{\expcap{Regional constraints guide differentiable radio-map optimization and shared station-count selection.}}
\label{fig:pipeline}
\end{figure}

\subsection{Regional Task Specification}
Drawing and language inputs specify masks and requirements. Appendix~\ref*{app:agent-loss} details prompts, parameter provenance, and the review contract. Corrected clear and multi-turn cases match completely, while missing and ambiguous requirements remain incorrectly accepted. Appendix~\ref*{app:language} reports these outcomes and the static-prompt null result.

Table~\ref{tab:task-contract} defines the task fields and threshold provenance. Overlapping masks retain separate requirements. Identical masks with disjoint qualifying signal ranges and required fractions summing to more than one are infeasible, since no pixel can satisfy both signal conditions.

\begin{table}[t]
\centering\small
\expcaption{\expcap{Regional task specification and validation conditions.}}
\label{tab:task-contract}
\begin{tabularx}{\linewidth}{@{}lXX@{}}\toprule
Field & Stored content & Validation condition \\\midrule
Deployment & Source ID and permitted mask & Nonempty free-space intersection \\
Service/protection & Region masks and Strong/Weak role & Valid geometry and map coordinates \\
Requirements & Threshold, required fraction, margin & Explicit values or named preset \\
Priorities & Regional objective priorities & Defined before optimization \\
Conflicts & Overlap and threshold relations & Joint requirements retained for evaluation \\
\bottomrule\end{tabularx}
\end{table}

\subsection{Regional Losses and Radio-Map Optimization}
Human--Agent interaction configures scene-specific masks, targets, and priorities within the fixed loss family. Sigmoid approximations make the binary regional coverage tests differentiable. The resulting constraint violations are $v_i^s=[\rho_i^s-\widetilde C_i^s]_+$ and $v_j^w=[\rho_j^w-\widetilde S_j^w]_+$. Peak-location penalties enforce the permitted deployment region for each transmitter. For violation $v_r$ with priority $q_r$, the constraint term is
\begin{equation}
\mathcal L_{con}=\frac{\sum_rq_r(\lambda_rv_r+\frac\mu2v_r^2)}{\sum_rq_r}
+\gamma(\max_rv_r)^2.
\label{eq:constraint_loss}
\end{equation}
This augmented-Lagrangian form combines regional penalties with a worst-violation penalty \citep{doi:10.1137/24M1706153}. The retained iteration is selected lexicographically by peak-location validity, regional constraint violation, and utility.

The frozen RadioDiff-based prior $G_\theta$ generates a per-transmitter radio map from each spatial latent input $Z_k$,
\begin{equation}
R_k=G_\theta(Z_k;B),\qquad
x_k^*=\arg\max_{u\in\mathcal D_k\cap\Omega}R_k(u).
\label{eq:latent_propagation}
\end{equation}
Three deterministic denoising diffusion implicit model (DDIM) steps map each latent input to its radio map \citep{song2021denoising,NEURIPS2020_4c5bcfec}. For multiple sources, logits $a_k$ define
\begin{equation}
w_k=w_{\min}+(1-Kw_{\min})\frac{e^{a_k}}{\sum_\ell e^{a_\ell}},\qquad w_{\min}=0.05.
\label{eq:source_weights}
\end{equation}
Gradients of the regional objectives update $Z_k$ and $a_k$ through denoising. The optimized map peak determines the transmitter coordinate, while regional map values determine coverage and suppression. Appendix~\ref*{app:qualitative} shows generated maps, with independent WinProp fields grouped by experiment in Appendix~\ref*{app:winprop}.

\subsection{Shared Count Selection}
One $K_{\max}=5$ optimization produces per-transmitter radio maps and power weights. Sorting the weights by $\pi$ yields
\begin{equation}
\mathcal C_k=\{\pi_1,\ldots,\pi_k\},\qquad
\widehat w_j=\frac{w_{\pi_j}}{\sum_{i\leq k}w_{\pi_i}}.
\label{eq:topk}
\end{equation}
Each deployment prefix uses its count-dependent transmit-power budget in Equation~\ref{eq:power_fusion}. For normalized constraint violation $V_k$, utility $U_k$, and tolerance $\tau=10^{-6}$, Auto-$K$ selects
\begin{equation}
k^\star=\min\{k:V_k\leq\tau\},\quad\text{if feasible, otherwise}\quad
k^\star=\arg\min_k(V_k,-U_k,k).
\label{eq:auto-k}
\end{equation}
Auto-$K$ evaluates all weight-ranked prefixes after one shared optimization and chooses $k^\star$ by Equation~\ref{eq:auto-k}; Full instead optimizes each count independently and provides the count-specific quality reference. The definitions and mechanism interpretation of the ordinal-prefix, best-subset, and equal-power controls are given in Appendix~\ref*{app:autok-controls}. Section~\ref{sec:auto-results} compares quality, station count, and computation time.

\section{Evaluation Protocol}
\label{sec:experiments}
The urban comparison uses the same $30$ OSM-derived scenes and three random seeds for NetAgent, AutoBS, and the learned-versus-uniform NetAgent power ablation, yielding $90$ scene--seed evaluations per condition. Maps are $256\times256$ pixels at $1$ m/pixel. Carrier frequency, bandwidth, and nominal power are $1.8$ GHz, $10$ MHz, and $43$ dBm respectively. Transmitter and receiver heights are $20$ m and $1.5$ m. NetAgent uses $50$ optimization epochs. WinProp independently evaluates deployments. Appendix~\ref*{app:implementation} gives implementation and aggregation details.

Sionna uses ray tracing, TR uses analytical propagation, and AutoBS uses sequential PPO \citep{schulman2017proximalpolicyoptimizationalgorithms,lee2025autobsautonomousbasestation}. Baselines use uniform power weights. Generative AI assisted language revision, record analysis, and plotting; the authors retain responsibility for the data and claims.

\begin{figure}[t]
\centering
\begin{minipage}{0.41\linewidth}
\centering
\includegraphics[width=0.95\linewidth]{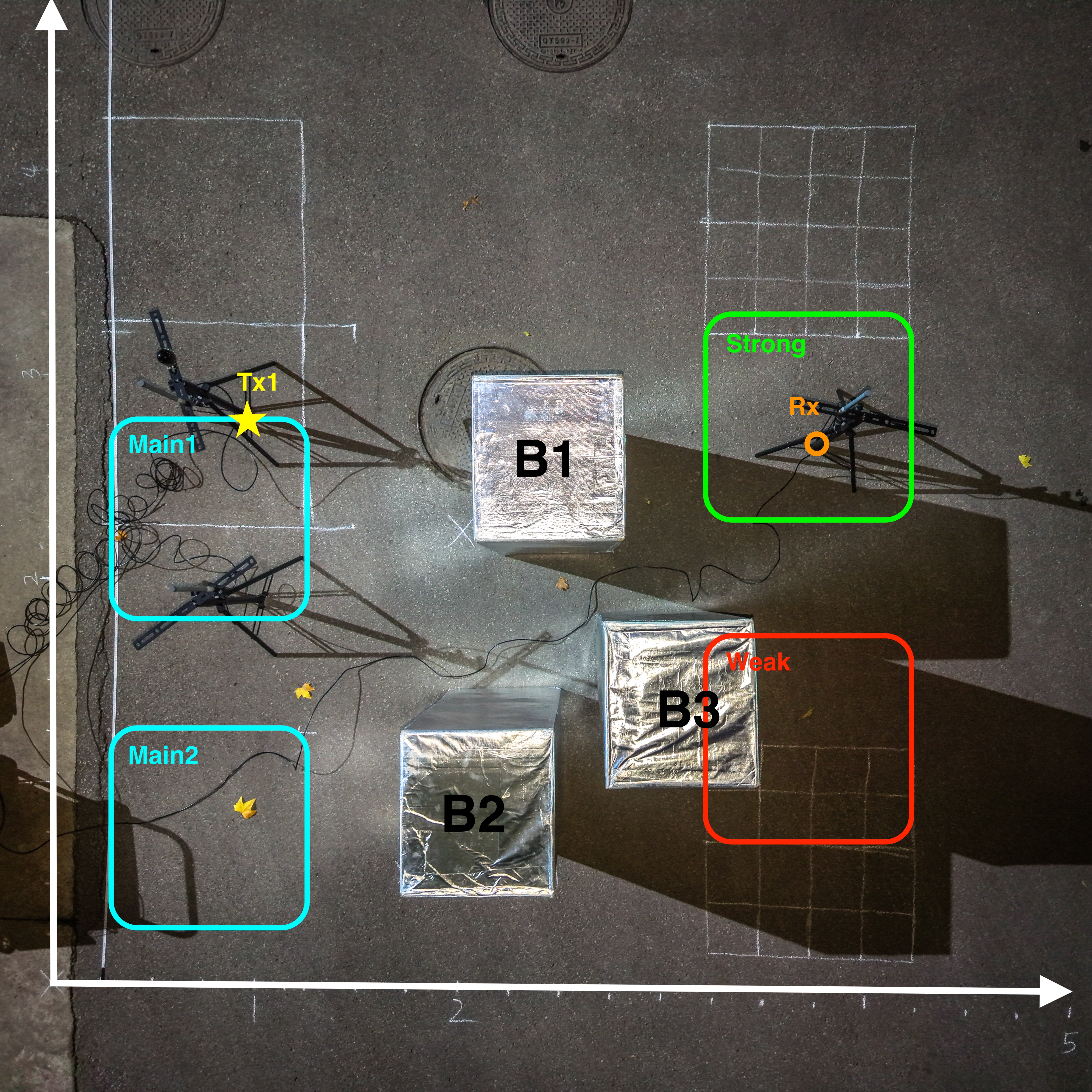}
\par\smallskip{\small (a) Scene A layout}
\end{minipage}\hspace{0.035\linewidth}
\begin{minipage}{0.41\linewidth}
\centering
\includegraphics[width=0.95\linewidth]{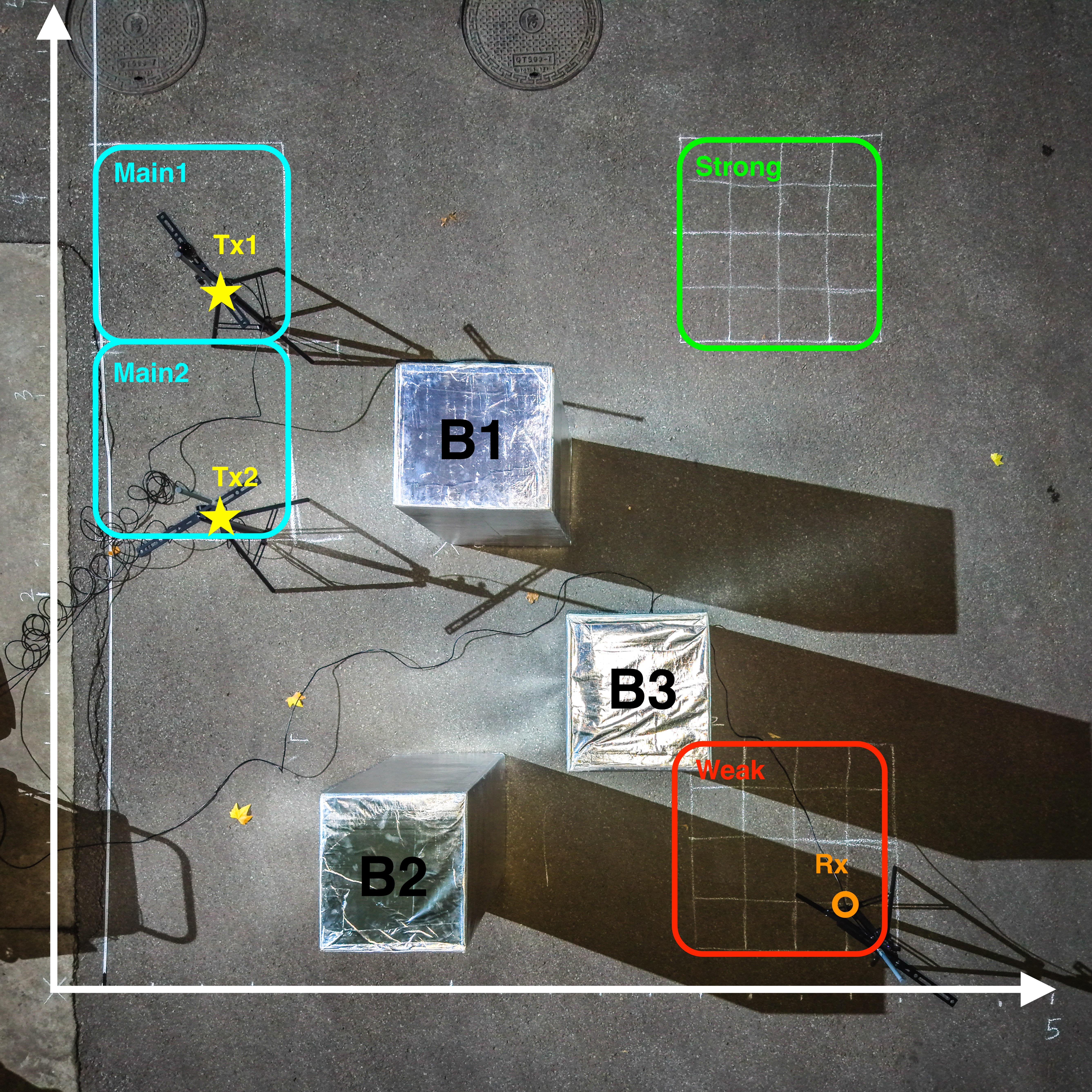}
\par\smallskip{\small (b) Scene B layout}
\end{minipage}
\meascaption{\measCap{Illustrative physical layouts for (a) Scene A and (b) Scene B. Appendix Figure~\ref*{fig:physical-layouts} gives the corresponding geometry and $K=2$ deployments.}}
\label{fig:measurement-photos}
\end{figure}

\subsection{Score and Attainment}
\label{sec:metrics}
We use two aggregate metrics across simulation and measurements. For service fraction $S$, suppression fraction $W$, Strong--Weak margin $M$, and coverage $C$, the uncapped metric is
\begin{equation}
\operatorname{Score}=\frac{S}{\rho_s}+\frac{W}{\rho_w}+\frac{M}{M_{\min}}+\frac{C}{\rho_c}.
\label{eq:score}
\end{equation}
Target completion is measured by
\begin{equation}
\operatorname{Attainment}=\frac14\left[
\operatorname{clip}_{[0,1]}\frac{S}{\rho_s}+\operatorname{clip}_{[0,1]}\frac{W}{\rho_w}
+\operatorname{clip}_{[0,1]}\frac{M}{M_{\min}}+\operatorname{clip}_{[0,1]}\frac{C}{\rho_c}\right].
\label{eq:attainment}
\end{equation}
Score retains above-target gains and measures aggregate performance. Attainment clips each component within each evaluated setting before averaging, so excess performance cannot compensate for a shortfall. A higher Score can therefore coexist with lower Attainment. Joint feasibility separately requires every regional constraint in Section~\ref{sec:problem}. Urban evaluation uses $(\rho_s,\rho_w,M_{\min},\rho_c)=(0.90,0.90,15\text{ dB},0.30)$ with full-map coverage $C_g$. Appendix~\ref*{app:implementation} specifies scene-dependent targets.

\subsection*{Experiments and Comparisons}
We evaluate the following six studies.
\begin{enumerate}
\item\label{exp:fixed}\label{exp:inference} Quality and optimization patterns for a fixed number of sources. We compare planning schemes for $K = 1, \dots, 5$. The "Joint NetAgent" approach updates all source maps and weights simultaneously, subject to coupled regional constraints. "Independent optimization" involves optimizing each source separately before aggregating them, with no interaction between the sources. "Conditional optimization" proceeds by optimizing a subsequent source while keeping the preceding source fixed. These control experiments are designed to determine whether the gains from cross-source coordination exceed those achievable through "restricted decomposition"--a scenario where joint coordinate updates are omitted from the search space. This comparison aims to disentangle the performance improvements derived from "planning" versus those from "learning weights."Appendix~\ref*{app:baseline-inference} defines the search spaces and reports inference-domain results.
\item\label{exp:allocation} Placement--allocation decomposition. At fixed $K$, compare uniform-power NetAgent with uniform-power AutoBS to measure the placement-method difference, then compare learned and uniform NetAgent weights to measure the incremental allocation gain. Both contrasts use the same $30$ scenes and three seeds per scene, separating the learned-weight contribution from the overall method gain.
\item\label{exp:count} Count selection. Auto-$K$, Full, and three source-selection controls are compared by Attainment, station count, and time over $90$ evaluations on a shared Main region covering $82.13\%$ of the canvas. Appendix~\ref*{app:autok-controls} defines the controls and the mechanism tested by each comparison.
\item\label{exp:runtime} Decision cost. Measure mean planning times under source-specific and shared deployment regions. Completed searches, timeout-limited runs, and throughput-based extrapolations are identified separately.
\item\label{exp:controls} Optimization controls. Separately test $10$--$100$ epochs, uniform versus synthetic expert priorities, and the optimality by testing additional, arbitrarily selected transmitter locations within the "main" region distinct from the optimized positions, as detailed in Appendix~\ref*{app:baselines}.
\item\label{exp:language} Language and interaction. Evaluate intent categories, expression perturbations, static versus runtime prompts, six human-checked cases, and launch behavior in Appendices~\ref*{app:language} and~\ref*{app:gate-tests}.
\end{enumerate}

\subsection{Physical Measurement Protocol}
\label{sec:physical-protocol}
The two $5\times5$ m layouts in Figure~\ref{fig:measurement-photos} each contain three obstacles and deployment, Strong, and Weak regions. Appendix Figure~\ref*{fig:physical-layouts} gives their geometry. Frequency, nominal power, obstacle height, and antenna height are $5.8$ GHz, $10$ dBm, $2$ m, and $1.2$ m.

Physical NetAgent inference uses the same $50$-epoch budget and learning rates as the stated main configuration: $2\times10^{-4}$ for latent inputs and $4\times10^{-2}$ for power weights. AutoBS uses uniform powers. Appendix~\ref*{app:physical} gives the remaining acquisition and inference details.

Each setting uses nine Strong and nine Weak points per method, yielding $288$ point records and $5715$ valid readings. We use the supplied corrected RSS column. Margin is the difference between regional mean RSS. At $K=2$, sequential transmitter measurements are fused in linear power.

The method-pooled Strong and Weak RSS interquartile ranges are $[-61.23,-53.02]$ and $[-76.35,-65.02]$ dBFS. We retain service and suppression cutoffs of $-60$ and $-75$ dBFS within these ranges, separated by the $15$ dB margin target. This retrospective, data-informed choice uses common cutoffs for every method. These instrument-scale thresholds are not calibrated receiver sensitivities. Section~\ref{sec:physical-results} tests a shared $\pm5$ dB neighborhood.

Measured $S$ and $W$ are the fractions passing their regional cutoffs. Coverage $C_{18}$ is the fraction of all eighteen points passing the service cutoff. Equations~\ref{eq:score} and~\ref{eq:attainment} use $(0.80,0.80,15\text{ dB},0.30)$ with $C=C_{18}$. The regional targets retain the physical task requirements, and coverage uses the urban normalization. Sampled $C_{18}$ and raster-wide $C_g$ have different spatial support, so cross-dataset Score magnitudes are not directly comparable. Appendix~\ref*{app:physical} records threshold provenance and aggregation.

\FloatBarrier
\section{Results}
\label{sec:results}
\subsection{Placement Quality and Source Allocation}
For Study~\ref{exp:fixed}, Table~\ref{tab:fixed-k-score} compares fixed-count deployment quality. \result{NetAgent exceeds uniform-power AutoBS at every count, with relative gains of $7.2$--$11.6\%$. Sionna has the highest recorded scores at $K=1$ and $K=2$; its higher-count and TR entries are N/A because exhaustive searches exceeded the evaluation time budget.}

\input{analysis/generated/fixed_k_table.tex}

\begin{figure}[!ht]
\centering
\includegraphics[width=0.95\linewidth]{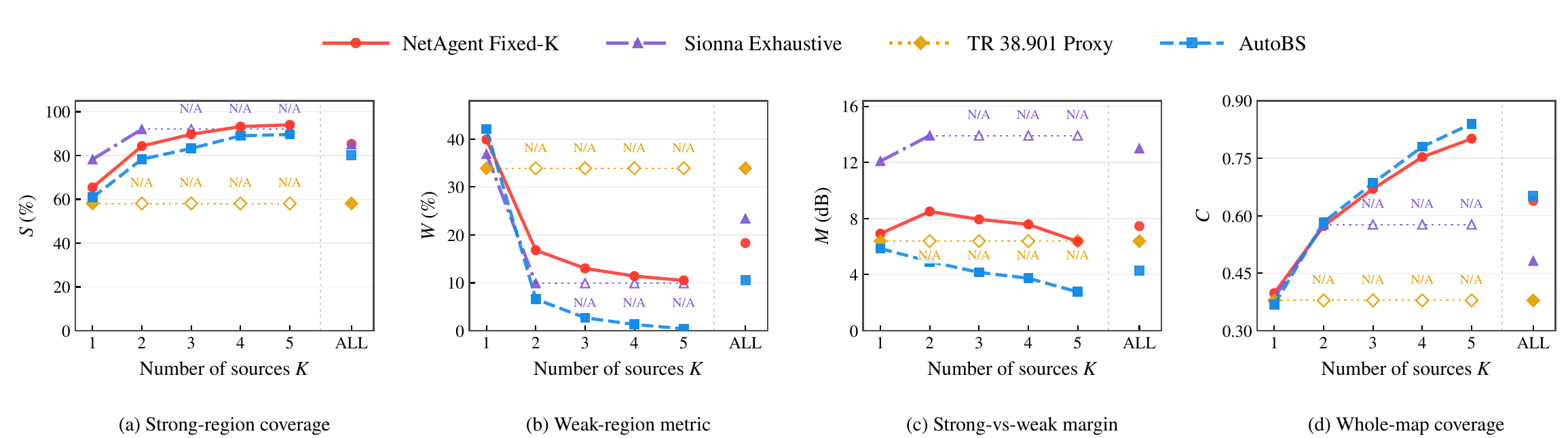}
\expcaption{\expcap{Fixed-$K$ urban SWMC results showing Strong coverage ($S$), Weak suppression ($W$), Strong--Weak margin ($M$), and whole-map coverage ($C_g$). N/A denotes exhaustive-search timeout.}}
\label{fig:fixed-k-swmc}
\end{figure}

Figure~\ref{fig:fixed-k-swmc} decomposes Score. \result{NetAgent's Strong coverage rises from $65.4\%$ to $94.0\%$ as $K$ grows, while Weak suppression falls from $39.9\%$ to $10.5\%$; for AutoBS, it falls from $42.1\%$ to $0.4\%$. NetAgent maintains larger Strong--Weak margins at every count, whereas AutoBS has higher whole-map coverage for $K\geq2$. These results show the service--protection trade-off under the count-dependent total-power budget.}

Study~\ref{exp:allocation} separates two gains on the same $90$ scene--seed cohort in Table~\ref{tab:weight-ablation}. Learned versus uniform NetAgent weights measures the allocation increment. Uniform-power NetAgent versus AutoBS measures the placement-method difference. \result{Over $K=2,\ldots,5$, the mean placement gain is $0.250$ Score ($6.7\%$), and learned weights add $0.093$ ($2.35\%$ over uniform-weight NetAgent).}
\input{analysis/generated/weight_ablation_table.tex}

\subsection{Shared Optimization and Count Selection}
\label{sec:auto-results}
Study~\ref{exp:count} compares shared count selection and source-selection variants in Table~\ref{tab:auto-k-results}. \result{Auto-$K$ attains $0.7083$ with mean count $1.80$, versus $0.7452$ and $2.32$ for Full. It retains $95.0\%$ of Full's Attainment with $22.4\%$ fewer stations and $72.8\%$ less mean decision time; the Attainment gap is $0.0369$.}

\input{analysis/generated/autok_table.tex}

\begin{figure}[!ht]
\centering
\includegraphics[width=0.95\linewidth]{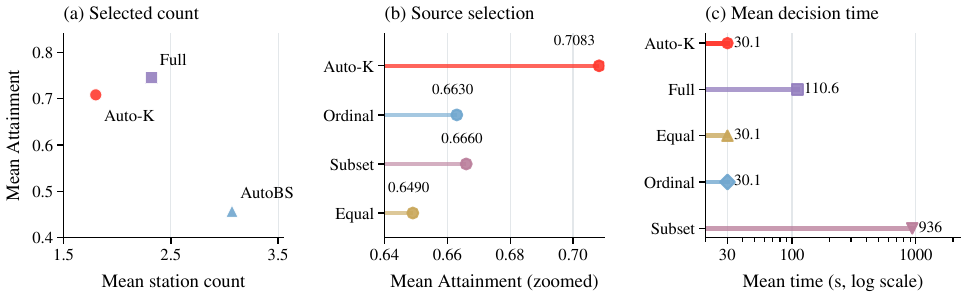}
\expcaption{\expcap{Station count, source selection, and mean decision time. Panel (b) zooms into Attainment 0.64--0.71.}}
\label{fig:planning}
\end{figure}

\result{The source-selection results in Table~\ref{tab:auto-k-results} favor the complete weight-ranked prefixes: best-subset selection improves on the ordinal prefix by only $0.0030$ Attainment while requiring $31.1$ times the mean decision time, and equal power performs below the complete method.} Full remains the independently optimized count reference. See Appendix~\ref*{app:autok-controls} for the mechanism definitions. Figure~\ref{fig:planning} reports Attainment and mean decision time across all evaluated items.

The mean selected station count also bounds the frequency of multi-station deployments. For counts between one and five,
\begin{equation}
\mathbb E[K]\leq1+4\Pr(K>1),\qquad
\Pr(K>1)\geq\frac{\mathbb E[K]-1}{4}.
\label{eq:count-bound}
\end{equation}
\result{The reported mean $1.80$ implies a multi-station fraction of at least $20\%$.}

\paragraph{Supplementary controls and interface checks.}
Study~\ref{exp:controls} tests optimization settings separately. Appendix~\ref*{app:epoch-results} reports WinProp scores of $3.918$, $3.923$, $3.977$, and $3.857$ at $10$, $25$, $50$, and $100$ epochs. \result{The $50$-epoch setting gives the highest observed score, while longer optimization is not uniformly better. Preregistered synthetic expert priorities exceed uniform priorities by $0.050$, whereas the tested BS1 subregion restriction reduces Score by $0.354$.} Appendices~\ref*{app:priority-results} and~\ref*{app:subregion-results} give these comparisons. Study~\ref{exp:language} reports parsing, prompt, and human-check outcomes in Appendix~\ref*{app:language}, with launch checks in Appendix~\ref*{app:gate-tests}.

\subsection{Decision Cost in Repeated Planning}
\label{sec:decision-time}
Study~\ref{exp:runtime} measures planning cost using an NVIDIA RTX PRO 6000 Blackwell Server Edition with $97.8$ GB memory, PyTorch $2.7.1$, CUDA $12.8$, and TensorFlow $2.15.1$. Completed decision times average the evaluated items and exclude process startup and checkpoint loading. The search budget is $1200$ s, with a $60$ s throughput probe used for marked projections. Table~\ref{tab:decision-time} reports both geometries. It distinguishes measured times, AutoBS throughput estimates, and exhaustive extrapolations after searches exceed the budget. Appendix~\ref*{app:timing} gives the projection basis.

\input{analysis/generated/runtime_table.tex}

\result{AutoBS is fastest at $0.57$--$0.81$ s, while NetAgent completes in $14.7$--$30.1$ s and retains its fixed-count quality advantage within a seconds-scale planning cycle. This supports planning-time electromagnetic-state updates, although it does not imply PHY-slot scheduling. Exhaustive search grows as a Cartesian product; high-count Sionna and TR runs exceed the $1200$ s budget, with projections reaching years or longer. Shared Auto-$K$ reduces mean decision time from $110.6$ s to $30.1$ s, a $3.67\times$ speedup.} Table~\ref*{tab:search-complexity} gives the corresponding candidate growth.

\subsection{Measured Deployment Performance}
\label{sec:physical-results}
\begin{figure}[!ht]
\centering
\includegraphics[width=0.95\linewidth]{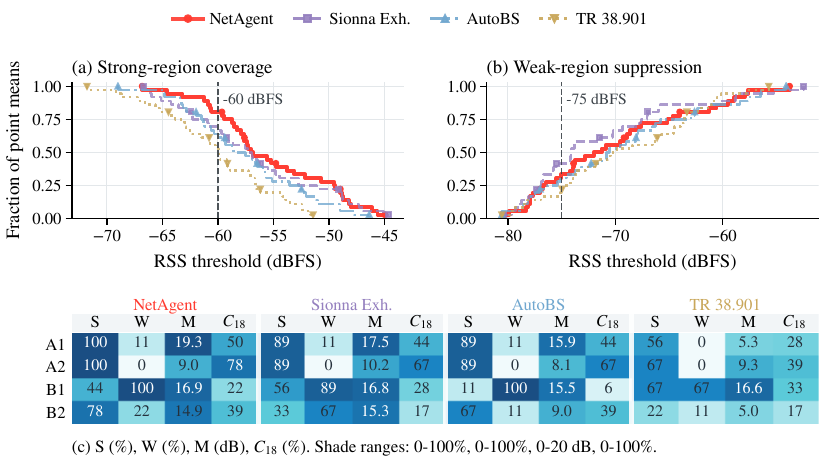}
\meascaption{\measCap{Measured RSS distributions and regional components, including sampled coverage, by setting.}}
\label{fig:measured-diagnostics}
\end{figure}

Table~\ref{tab:measured-complete} compares four methods in Scenes A and B, illustrated in Figure~\ref{fig:measurement-photos}(a,b) and detailed geometrically in Appendix Figure~\ref*{fig:physical-layouts}. A1/A2 denote Scene A with one/two transmitters, and B1/B2 denote Scene B with one/two transmitters. \result{NetAgent achieves the highest mean Score of $3.999$, exceeding Sionna Exhaustive by $0.353$ and AutoBS by $0.712$, and leads in A1, A2, and B2. TR~38.901 leads in B1 with $3.888$, followed by Sionna at $3.852$ and NetAgent at $3.673$. Mean Attainment is $0.7675$ for NetAgent and $0.7651$ for Sionna across the four settings.} The added $C_{18}$ column reports sampled service coverage over all eighteen points and corresponds to the coverage cells in Figure~\ref{fig:measured-diagnostics}.
\input{analysis/generated/measured_table.tex}

\paragraph{Placement at common single-transmitter power.}
At $K=1$, all methods use $10$ dBm. In Table~\ref{tab:measured-complete}, NetAgent's A1/B1 mean Score is $4.006$, versus $3.874$ for Sionna and $3.200$ for AutoBS. Figure~\ref{fig:measured-diagnostics} shows the measured components and sampled coverage. \result{Sionna's higher mean Attainment ($0.8449$ versus $0.8044$) illustrates the distinct rankings induced by uncapped Score and target completion.}

\paragraph{Consistency and threshold sensitivity.}
Table~\ref{tab:consistency} reports Score consistency across settings. \result{NetAgent has the highest median and minimum and the smallest maximum gap to the setting-wise best ($0.215$ versus $0.715$ for Sionna), with each setting's winner selected independently.} Table~\ref{tab:measured-constraints} places the corresponding NetAgent violations beside this consistency summary.
\begin{table}[!ht]
\centering
\begin{minipage}{0.54\linewidth}
\input{analysis/generated/consistency_table.tex}
\end{minipage}\hfill
\begin{minipage}{0.44\linewidth}
\input{analysis/generated/constraints_table.tex}
\end{minipage}
\end{table}

\begin{figure}[!ht]
\centering
\includegraphics[width=0.95\linewidth]{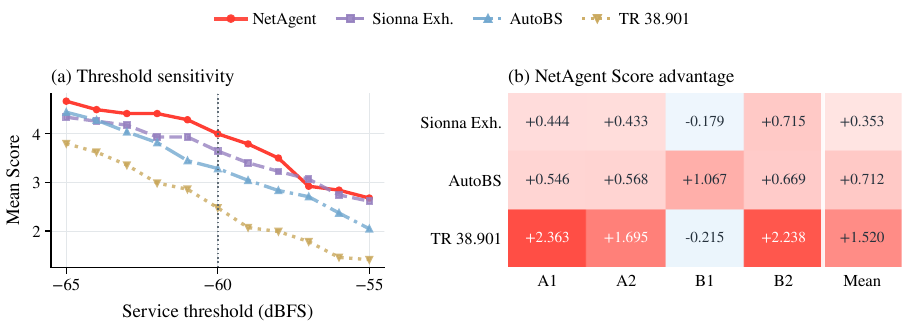}
\meascaption{\measCap{Service-threshold sensitivity at fixed suppression and setting-wise Score differences.}}
\label{fig:robustness}
\end{figure}

Figure~\ref{fig:robustness} varies service cutoff with suppression fixed at $-75$ dBFS and shows Score differences. \result{Across a two-dimensional $1$ dB threshold grid, NetAgent leads in $107$ of $121$ pairs and Sionna in $14$.} Appendix~\ref*{app:measurement-sensitivity} reports the grid and Attainment.

\paragraph{Regional constraints and propagation models.}
Figure~\ref{fig:measured-diagnostics} pools $36$ point means per method and region. \result{NetAgent and Sionna achieve $80.6\%$ versus $66.7\%$ service and $33.3\%$ versus $41.7\%$ suppression. No method satisfies all three $80\%$, $80\%$, and $15$ dB targets in one setting.} Table~\ref{tab:measured-constraints} gives the setting-wise violations. The $0.30$ sampled-coverage value is a normalization reference, not an extra feasibility condition.
\section{Discussion and Conclusion}
\label{sec:conclusion}
NetAgent selects station locations and allocates transmit power through radio-map optimization. Shared optimization provides weight-ranked prefixes for count selection. Uniform-power comparisons establish placement performance at common nominal power. Source-selection ablations and physical measurements quantify deployment quality, regional violations, and planning cost. TR~38.901 is a 3GPP technical report defining channel models for $0.5$--$100$ GHz \citep{3gpp38901}. The measured comparison with its UMi proxy supports site-specific radio maps in future standardized planning procedures, with common regional masks, power budgets, and measurement-based constraint tests. \result{Across the experiments, uncapped Score and Attainment distinguish aggregate performance from target completion, and shared Auto-$K$ reduces decision time while retaining most of Full's Attainment. Across all four physical settings, NetAgent has the highest mean Score and mean Attainment. For the single-transmitter settings alone, Sionna has higher mean Attainment.}

\subsection*{AI Use Statement}
Generative AI assisted language revision, analysis of supplied records, and plotting scripts. The authors retain responsibility for the experimental data and claims.

\subsection*{Reproducibility Statement}
Implementation details and measurement acquisition are reported in Appendices~\ref*{app:implementation} and~\ref*{app:physical}. Human-checked cases are reported in Appendix~\ref*{app:human}. Experiment records identify prompts, tests, and field maps.

\clearpage
\bibliography{iclr2027_conference}
\bibliographystyle{iclr2027_conference}

\end{document}

%% file: math_commands.tex
\usepackage{amsmath,amsfonts,bm}

\def\eqref#1{equation~\ref{#1}}

\def\1{\bm{1}}

\DeclareMathAlphabet{\mathsfit}{\encodingdefault}{\sfdefault}{m}{sl}
\SetMathAlphabet{\mathsfit}{bold}{\encodingdefault}{\sfdefault}{bx}{n}



%% file: analysis/generated/fixed_k_table.tex
\begin{table}[!ht]
\centering\small
\expcaption{\rev{Urban fixed-count scores with transmitter-specific deployment regions.}}
\label{tab:fixed-k-score}
\renewcommand{\arraystretch}{1.06}
\setlength{\tabcolsep}{3.5pt}
\begin{tabular*}{\linewidth}{@{\extracolsep{\fill}}@{}lrrrrrr@{}}
\toprule
Method & $K=1$ & $K=2$ & $K=3$ & $K=4$ & $K=5$ & Matched mean \\
\midrule
\rowcolor{newrow}\mainmethod{NetAgent} & \mainmethod{3.128} & \mainmethod{3.692} & \mainmethod{\best{3.977}} & \mainmethod{\best{4.226}} & \mainmethod{\best{4.322}} & \mainmethod{\best{3.869}} \\
Sionna Exhaustive & \best{3.447} & \best{4.008} & N/A & N/A & N/A & N/A \\
TR 38.901 Proxy & 2.815 & N/A & N/A & N/A & N/A & N/A \\
AutoBS & \underline{2.917} & \underline{3.307} & \underline{3.611} & \underline{3.903} & \underline{4.026} & \underline{3.553} \\
\midrule\rowcolor{emphblue}Gain over AutoBS & $7.2\%$ & $11.6\%$ & $10.1\%$ & $8.3\%$ & $7.4\%$ & $8.9\%$ \\
\bottomrule\end{tabular*}
\par\smallskip{\footnotesize Matched means cover all five counts. Red marks the main method. Bold marks the best value. An underline marks the next worse result after the main method. N/A denotes a search exceeding the $1200$ s budget.}
\end{table}

%% file: analysis/generated/weight_ablation_table.tex
\begin{table}[!ht]
\centering\small
\expcaption{\rev{Fixed-$K$ weight ablation and uniform-power AutoBS placement control on the common urban cohort.}}
\label{tab:weight-ablation}
\renewcommand{\arraystretch}{1.06}
\setlength{\tabcolsep}{3.4pt}
\begin{tabular*}{\linewidth}{@{\extracolsep{\fill}}@{}lrrrrr@{}}
\toprule
Score / Score difference & $K=2$ & $K=3$ & $K=4$ & $K=5$ & Mean \\
\midrule
\rowcolor{newrow}\mainmethod{NetAgent learned weights} & \mainmethod{\best{3.692}} & \mainmethod{\best{3.977}} & \mainmethod{\best{4.226}} & \mainmethod{\best{4.322}} & \mainmethod{\best{4.054}} \\
NetAgent uniform weights & \underline{3.611} & \underline{3.868} & \underline{4.166} & \underline{4.200} & \underline{3.961} \\
AutoBS uniform power & 3.307 & 3.611 & 3.903 & 4.026 & 3.712 \\
\midrule
Learned-weight increment & $+0.081$ & $+0.109$ & $+0.060$ & $+0.122$ & $+0.093$ \\
Uniform-power placement gain & $+0.304$ & $+0.257$ & $+0.263$ & $+0.174$ & $+0.250$ \\
\bottomrule
\end{tabular*}
\par\smallskip{\footnotesize Weight increment = NetAgent learned $-$ uniform. Placement gain = uniform-power NetAgent $-$ AutoBS. All conditions use the same 30 scenes and three seeds per scene.}
\end{table}

%% file: analysis/generated/autok_table.tex
\begin{table}[!ht]
\centering\small
\expcaption{\rev{Station-count selection and source-selection ablations with a shared deployment region.}}
\label{tab:auto-k-results}
\renewcommand{\arraystretch}{1.06}
\setlength{\tabcolsep}{3.5pt}
\begin{tabular*}{\linewidth}{@{\extracolsep{\fill}}@{}lrrrr@{}}
\toprule
Method / variant & Mean $K$ & Attainment $\uparrow$ & $\Delta$ attainment & Mean time (s) \\
\midrule
\rowcolor{newrow}\mainmethod{NetAgent Auto-$K$} & \mainmethod{\best{1.80}} & \mainmethod{0.7083} & \mainmethod{0} & \mainmethod{30.1} \\
NetAgent Full & \underline{2.32} & \best{0.7452} & \best{$+0.0369$} & \underline{110.6} \\
AutoBS & 3.07 & 0.4570 & $-0.2513$ & \best{0.62} \\
\midrule
Ordinal prefix & N/A & 0.6630 & $-0.0453$ & 30.1 \\
Best subset & N/A & \underline{0.6660} & \underline{$-0.0423$} & 936.0 \\
Equal power & N/A & 0.6490 & $-0.0593$ & 30.1 \\
\bottomrule\end{tabular*}
\par\smallskip{\footnotesize Attainment summarizes the reported evaluation cohort. $\Delta$ is relative to Auto-$K$. N/A marks quantities not defined by that variant or not reported for that row.}
\end{table}

%% file: analysis/generated/runtime_table.tex
\begin{table}[!ht]
\centering\small
\expcaption{\rev{Decision times by geometry and station count.}}
\label{tab:decision-time}
\renewcommand{\arraystretch}{1.06}
\setlength{\tabcolsep}{2.5pt}
\begin{tabular*}{\linewidth}{@{\extracolsep{\fill}}@{}lrrrrr@{}}
\toprule
Method & $K=1$ & $K=2$ & $K=3$ & $K=4$ & $K=5$ \\
\midrule
\multicolumn{6}{l}{Transmitter-specific deployment regions} \\
\rowcolor{newrow}\mainmethod{NetAgent} & \mainmethod{14.7 s} & \mainmethod{17.3 s} & \mainmethod{20.1 s} & \mainmethod{24.3 s} & \mainmethod{29.2 s} \\
AutoBS & \best{0.67 s} & \best{0.71 s} & \best{0.74 s} & \best{0.76 s} & \best{0.81 s} \\
Sionna & \underline{16.9 s} & \underline{62.7 s} & 47.3 h$^\dagger$ & 26.0 yr$^\dagger$ & $1.52\times10^5$ yr$^\dagger$ \\
TR 38.901 Proxy & 102.0 s & 4.11 d$^\dagger$ & 40.0 yr$^\dagger$ & $1.80\times10^5$ yr$^\dagger$ & $9.92\times10^8$ yr$^\dagger$ \\
\midrule\multicolumn{6}{l}{Shared deployment region} \\
\rowcolor{newrow}\mainmethod{NetAgent} & \mainmethod{16.6 s} & \mainmethod{17.9 s} & \mainmethod{21.3 s} & \mainmethod{24.7 s} & \mainmethod{30.1 s} \\
AutoBS & \best{0.57 s} & \best{0.59 s} & \best{0.61 s} & \best{0.64 s} & \best{0.68 s} \\
Sionna & \underline{354.3 s} & 2.30 h$^\dagger$ & 11.8 yr$^\dagger$ & $5.77\times10^5$ yr$^\dagger$ & $2.81\times10^{10}$ yr$^\dagger$ \\
TR 38.901 Proxy & 50.5 min$^\dagger$ & 3.78 yr$^\dagger$ & $1.84\times10^5$ yr$^\dagger$ & $9.00\times10^9$ yr$^\dagger$ & $4.39\times10^{14}$ yr$^\dagger$ \\
\bottomrule
\end{tabular*}
\par\smallskip{\footnotesize Ranks include AutoBS throughput estimates. $^\dagger$ Exhaustive-search durations projected after the $1200$ s timeout are excluded from ranking.}
\end{table}

%% file: analysis/generated/measured_table.tex
\begin{table}[!ht]
\centering\footnotesize
\meascaption{\measCap{Measured Score, Attainment, and sampled coverage across both layouts and station counts.}}
\label{tab:measured-complete}
\renewcommand{\arraystretch}{1.02}
\setlength{\tabcolsep}{2.6pt}
\begin{tabular*}{\linewidth}{@{\extracolsep{\fill}}@{}lrrrrrrrrrr@{}}
\toprule
& \multicolumn{4}{c}{Score by setting $\uparrow$} & \multicolumn{2}{c}{Mean $\uparrow$} & \multicolumn{4}{c}{Mean components} \\
\cmidrule(lr){2-5}\cmidrule(lr){6-7}\cmidrule(lr){8-11}
Method & A1 & A2 & B1 & B2 & Score & Attainment & $S$ (\%) & $W$ (\%) & $M$ (dB) & $C_{18}$ (\%) \\
\midrule
\rowcolor{newrow}
\mainmethod{NetAgent} & \mainmethod{\best{4.339}} & \mainmethod{\best{4.443}} & \mainmethod{3.673} & \mainmethod{\best{3.541}} & \mainmethod{\best{3.999}} & \mainmethod{\best{0.7675}} & \mainmethod{\best{80.6}} & \mainmethod{33.3} & \mainmethod{\best{15.02}} & \mainmethod{\best{47.2}} \\
Sionna Exh. & \underline{3.896} & \underline{4.010} & 3.852 & 2.826 & \underline{3.646} & \underline{0.7651} & \underline{66.7} & \best{41.7} & \underline{14.93} & \underline{38.9} \\
AutoBS & 3.793 & 3.875 & \underline{2.606} & \underline{2.872} & 3.287 & 0.6613 & 63.9 & \underline{30.6} & 12.15 & \underline{38.9} \\
TR 38.901 & 1.976 & 2.748 & \best{3.888} & 1.303 & 2.479 & 0.5874 & 52.8 & 19.4 & 9.06 & 29.2 \\
\bottomrule\end{tabular*}
\par\smallskip{\footnotesize A1 denotes layout A with $K=1$. $C_{18}$ is the fraction of all eighteen sampled points passing the service cutoff. Means weight the four settings equally. Ranks use unrounded values. Underlining marks the next result below NetAgent.}
\end{table}

%% file: analysis/generated/consistency_table.tex
\makeatletter\def\@captype{table}\makeatother
\centering\scriptsize
\meascaption{\measCap{Score consistency across the four physical settings.}}
\label{tab:consistency}
\renewcommand{\arraystretch}{1.02}
\setlength{\tabcolsep}{2.6pt}
\begin{tabular*}{\linewidth}{@{\extracolsep{\fill}}@{}lrrrr@{}}
\toprule
& \multicolumn{2}{c}{Score} & \multicolumn{2}{c}{Gap to setting-wise best Score} \\
\cmidrule(lr){2-3}\cmidrule(lr){4-5}
Method & Median $\uparrow$ & Minimum $\uparrow$ & Mean $\downarrow$ & Maximum $\downarrow$ \\
\midrule
\rowcolor{newrow}
\mainmethod{NetAgent} & \mainmethod{\best{4.006}} & \mainmethod{\best{3.541}} & \mainmethod{\best{0.054}} & \mainmethod{\best{0.215}} \\
Sionna Exh. & \underline{3.874} & \underline{2.826} & \underline{0.407} & \underline{0.715} \\
AutoBS & 3.333 & 2.606 & 0.766 & 1.282 \\
TR 38.901 & 2.362 & 1.303 & 1.574 & 2.363 \\
\bottomrule\end{tabular*}
\par\smallskip{\footnotesize Gap is the best measured Score in a setting minus the method Score.}

%% file: analysis/generated/constraints_table.tex
\makeatletter\def\@captype{table}\makeatother
\centering\scriptsize
\meascaption{\measCap{Measured NetAgent normalized constraint violations.}}
\label{tab:measured-constraints}
\renewcommand{\arraystretch}{1.02}
\setlength{\tabcolsep}{2.6pt}
\begin{tabular*}{\linewidth}{@{\extracolsep{\fill}}@{}lrrr@{}}
\toprule
& \multicolumn{3}{c}{Normalized constraint violation $\downarrow$} \\
\cmidrule(lr){2-4}
Setting & $v_s$ & $v_w$ & $v_m$ \\
\midrule
A1 & \mainmethod{\best{0.000}} & \mainmethod{0.861} & \mainmethod{\best{0.000}} \\
A2 & \mainmethod{\best{0.000}} & \mainmethod{1.000} & \mainmethod{0.399} \\
B1 & \mainmethod{0.444} & \mainmethod{\best{0.000}} & \mainmethod{\best{0.000}} \\
B2 & \mainmethod{0.028} & \mainmethod{0.722} & \mainmethod{0.005} \\
\bottomrule\end{tabular*}
\par\smallskip{\footnotesize $v_s=[1-S/0.8]_+$, $v_w=[1-W/0.8]_+$, $v_m=[1-M/15]_+$. A zero denotes a satisfied constraint.}